\documentclass[aps,prd,twocolumn,nofootinbib,longbibliography,floatfix]{revtex4-2}
\usepackage[utf8]{inputenc}
\usepackage{amsmath,amssymb,bm}
\usepackage{graphicx}
\usepackage[colorlinks=true,allcolors=blue]{hyperref}

\newcommand{\MBH}{M_{\rm BH}}
\newcommand{\Mh}{M_{\rm h}}
\newcommand{\dd}{\mathrm{d}}
\newcommand{\avg}[1]{\left\langle #1\right\rangle}
\newcommand{\kst}{k_{\rm static}}
\newcommand{\kirr}{k_{\rm irr}}
\newcommand{\ksl}{k_{\rm slow}}

\begin{document}

\title{Magnetic tidal Love number of a black hole in a collisionless halo}

\author{Sabyasachi Pal}
\email{sabya.pal@gmail.com}
\homepage[ORCID: ]{https://orcid.org/0000-0003-2325-8509}
\author{Subhadeep Dutta}

\affiliation{Department of Pure and Applied Sciences, Midnapore City College, Bhadutala, Paschim Medinipur, West Bengal 721129, India}

\begin{abstract}
The axial (magnetic) tidal Love number of a black hole surrounded by matter depends on how the matter's axial stress-energy perturbation is determined. Fluid models require a closure prescription, and the two in common use, strictly static and irrotational, give different results. For collisionless matter we derive the perturbation from the linearized Vlasov equation with a retarded tide. In the slow-tide limit, and for even $\ell$, an isotropic halo of precessing orbits, none lost to capture, reproduces the strictly static closure exactly. At high frequency the velocity field approaches the irrotational limit. Anisotropic halos generally obey neither closure. In the models studied, radially biased orbits reduce the slow-tide $\ell=2$ Love number when the halo dominates the apsidal precession. In this regime, the slow-tide Love number ranges from $0.29$ to $0.86$ times its static value for halos whose anisotropy increases outward. The trend reverses when relativistic precession dominates, and tangential bias can then make the Love number negative. For circular orbits, the static problem in full general relativity reduces to a single equation with a radial permeability, whose zeros generically preclude a regular static solution. We also study adiabatically grown dark matter spikes, whose orbits are tangentially biased, and compute the precession from the density of the truncated spike itself. Let $r_t$ be the radius at which the two contributions to the apsidal precession would cancel in an untruncated spike. For nearly Keplerian orbits and the range of cusp slopes studied, both truncation prescriptions give a negative correction to the static closure for spikes that end inside about $2\,r_t$, except close to the black hole, where capture is important. For spikes that extend beyond about $4\,r_t$, the correction is positive. Between these radii, its sign and magnitude depend on the truncation. For a weak electric-type tide on a light halo, the slow response differs from the strictly static one even for isotropic orbits, and relativistic precession again amplifies the effect of anisotropy. Direct particle integrations support the predicted orbital response in each regime.
\end{abstract}

\maketitle

\section{Introduction}

Black holes in galaxies are surrounded by stars, gas and dark matter, which can leave an imprint on gravitational-wave signals \cite{Barausse2014,Cardoso2022a,Cardoso2022b}. Part of this imprint is tidal. Since the static Love numbers of an isolated Schwarzschild black hole vanish \cite{Binnington2009,Damour2009}, a nonzero value signals matter around the hole or a departure from general relativity \cite{Cardoso2020,DeLuca2023,Chakraborty2026,Ghosh2026}.

In the axial (magnetic) sector, a fluid description of the matter has a closure ambiguity that is absent in vacuum. The magnetic Love number of a star is known to depend on whether the fluid is taken to be strictly static or irrotational \cite{Landry2015,Pani2018}, and the same ambiguity appears for a black hole in a halo \cite{Chakraborty2025,DOnofrio2026,ZhaoPani2026,Bhowmik2026}. Zhao and Pani \cite{ZhaoPani2026} describe the halo as an anisotropic effective fluid, in which two functions in the axial stress-energy perturbation remain undetermined until one or another closure is imposed. Zhao and Pani~\cite{ZhaoPani2026} argue that the discrepancy raises questions about what the two closures mean physically and whether they are consistent.

Dark matter and stars are collisionless to a good approximation. Once the unperturbed distribution of orbits is specified, the Vlasov equation determines their tidal response. The kinetic theory of relativistic star clusters has a long history \cite{Einstein1939,IpserThorne1968}. In particular, Semenzato and Ipser \cite{Semenzato1981} derived the odd-parity perturbation equations of collisionless clusters, including the shear stress, and studied stability with a variational principle for the normal modes. Their clusters are isotropic and have a regular center, and they did not consider a tidal field or Love numbers. In our problem the matter surrounds a black hole and responds to an external tide, and its orbits may be anisotropic. 
For a slow axial tide of even $\ell$, an isotropic halo with distribution $f_0(E)$ obeys the strictly static closure exactly if its orbits precess and none are lost to capture by the black hole. Departures from this closure depend on orbital anisotropy and precession. Collisionless linear response in action-angle variables is also standard in Newtonian stellar dynamics \cite{Weinberg1998,RozierErrani2024}, and negative magnetic Love numbers have been found before with effective fluids \cite{ZhaoPani2026}. We are not aware of an earlier kinetic calculation of the axial tidal response of a black hole in a halo.

Our main results are as follows. In a slow axial tide of even $\ell$, an isotropic halo $f_0(E)$ obeys the strictly static closure exactly, provided that its orbits precess and that none have been lost to capture by the black hole. Anisotropic halos in general obey neither closure (Sec.~\ref{sec:slow}). Even for isotropic orbits, the slow electric-type quadrupole response differs from its strictly static counterpart (Sec.~\ref{sec:electric}). For circular orbits, the static equation can be written in full general relativity as a source-free magnetostatic problem with a radial permeability $\mu(r)$ [Eqs.~(\ref{eq:medium}) and (\ref{eq:mu})]. If $\mu$ vanishes inside the halo, a regular solution does not generally exist.

In the models studied, radial anisotropy lowers the Love number and tangential anisotropy raises it when the halo dominates the orbital precession. Both trends reverse when relativistic precession dominates, and they are then amplified by the slowness of the precession (Fig.~\ref{fig:anisotropy}). Adiabatically grown dark matter spikes contain both regimes. We compute the response of the entire spike using the gravitational field of its own truncated density. We then examine how the truncation affects the sign and magnitude of the response (Sec.~\ref{sec:spike}). The same slow precession enters the weak-field response of a light halo to an electric-type tide (Sec.~\ref{sec:electric}).

Section~\ref{sec:setup} sets up the kinetic problem, and Sec.~\ref{sec:slow} gives the results for slow tides. The two precession regimes and the spikes that connect them are treated in Secs.~\ref{sec:heavy}--\ref{sec:spike}, and electric-type tides in Sec.~\ref{sec:electric}. The tests are described in Sec.~\ref{sec:tests} and the limitations in Sec.~\ref{sec:discussion}. We use units with $G=c=1$.

\section{Kinetic description of the axial response}
\label{sec:setup}

\subsection{Background and perturbation}
The background is
\begin{equation}
\dd s^2=-A(r)\,\dd t^2+\frac{\dd r^2}{B(r)}+r^2\dd\Omega^2,\quad B=1-\frac{2M(r)}{r},
\end{equation}
with density $\rho$, radial pressure $p_r$ and tangential pressure $p_t$. In the Regge--Wheeler gauge \cite{ReggeWheeler1957}, the axial perturbation is $\delta g_{tA}=h_0 S_A$ and $\delta g_{rA}=h_1S_A$, where $S_A=\epsilon_A{}^B\partial_BY_{\ell m}$ is the odd vector harmonic on the unit sphere, normalized so that $\int S_AS^{A*}\,\dd\Omega=\ell(\ell+1)$. The axial stress-energy perturbation is described, in the notation of Ref.~\cite{ZhaoPani2026}, by functions $U$ and $X$: $\delta T_{tA}=-(\rho h_0+U)S_A$ and $\delta T_{rA}=[p_rh_1+(p_r-p_t)X]S_A$. We add the axial angular shear stress
\begin{equation}
\delta T_{AB}=\tau\,S_{(A:B)},
\end{equation}
which Ref.~\cite{ZhaoPani2026} sets to zero. For even $\ell$ it vanishes in the static limit, but it is present when the fields depend on time. In a static field only $h_0$ and $U$ matter, and
\begin{equation}
\begin{split}
B h_0''&-4\pi r(\rho+p_r)h_0'-\biggl[\frac{\ell(\ell+1)}{r^2}-\frac{4M}{r^3}\\
&+8\pi(\rho-p_r+2p_t)\biggr]h_0=16\pi U .
\end{split}
\label{eq:h0}
\end{equation}
The strictly static closure is $U=0$, and the irrotational closure is $U=-(\rho+p_t)h_0$.

\subsection{Linearized Vlasov equation}
A particle of unit mass has the Hamiltonian
\begin{equation}
H_0=\sqrt{A\left(1+Bp_r^2+\frac{L^2}{r^2}\right)}=E ,
\end{equation}
conjugate to coordinate time. To first order, the axial field adds
\begin{equation}
H_1=-\frac{S^Ap_A}{r^2}\left(h_0+\frac{AB\,p_r}{E}h_1\right).
\label{eq:H1}
\end{equation}
The background orbits are integrable, so we expand in the angles of the unperturbed motion. Let $\Omega_r$ and $\Omega_\psi$ be the radial and azimuthal frequencies in time $t$. For $\ell=2$ only the in-plane harmonics $m=\pm1$ contribute, and we define
\begin{equation}
\omega_n=\Omega_\psi+n\,\Omega_r .
\end{equation}
For the $m=1$ component of a field $\propto e^{-i\omega t}$ the solution is
\begin{equation}
f_{1,n}=\frac{\omega_n\,\partial_Ef_0+\partial_Lf_0}{\omega_n-\omega}\,H_{1,n},
\label{eq:f1}
\end{equation}
and the $m=-1$ component follows by reversing the signs of $\omega_n$ and $\partial_Lf_0$. Here $m$ is measured in the orbital plane. We work to linear order in the tide at fixed $f_0$ and take the retarded response of a halo that is undisturbed in the distant past. Then $\omega$ lies in the upper half plane, above any growing mode, and the response at real $\omega$ is the analytic continuation $\omega\to\omega+i0^+$. We take $\omega\to0$ in the retarded response function. This slow-tide limit describes how the halo follows a slowly applied tide only if the limit exists and the background is stable. The background distribution $f_0(E,L)$ is normalized so that $\int\dd\Gamma f_0$ is the rest mass, with $\dd\Gamma=\dd^3x\,\dd^3p$ and $p_i$ the canonical momenta. The stress-energy perturbation, and hence $U$, $X$ and $\tau$, is a velocity moment of $f_1$ together with the explicit metric terms given in Appendix~\ref{app:stress}, so no closure is needed.

\subsection{Definition of the Love number}
Outside the matter, in vacuum of mass $M$, the static solutions are $h_0=A\,y$ with $y=r^3$ and $y=Q(r)$, where
\begin{equation}
Q=5r^3\int_r^\infty\frac{\dd x}{x^6(1-2M/x)^2}=r^{-2}\left[1+O(M/r)\right].
\end{equation}
We consider halos that end at a finite radius $R$ and define the $\ell=2$ magnetic Love number $k$ by
\begin{equation}
y=r^3-3kL_0^5\,Q(r),
\label{eq:kdef}
\end{equation}
where $L_0$ is a normalization length. Only the product $kL_0^5$ is independent of the choice of $L_0$. Defined this way, with the sign and normalization of Ref.~\cite{ZhaoPani2026}, $k$ describes the hole and the halo together. We use a finite edge because profiles without compact support introduce logarithms \cite{DOnofrio2026}, and the finite part, and even its sign, then depend on convention. With an edge, at leading order in the halo compactness,
\begin{equation}
\kst L_0^5=\frac{\Mh}{5}\avg{r^4},\qquad \kirr=-\frac{\kst}{3},
\label{eq:kstat}
\end{equation}
where $\avg{\cdot}$ is an average over the halo mass. The weight $r^4$ makes the Love number most sensitive to the outer halo, as Ghosh \emph{et al.}\ \cite{Ghosh2026} also find for Einstein-cluster halos parametrized by their enclosed mass. For example, a light halo of uniform density has $\kst=3\Mh/35R$ if $L_0=R$. At density jumps $y$ and the flux $A^{3/2}B^{1/2}y'$, multiplied by $\mu$ of Sec.~\ref{sec:slow} for circular orbits, are continuous.

\section{Slow tides}
\label{sec:slow}

\subsection{Isotropic halos}
If $f_0=f_0(E)$ and $\omega_n\ne0$, Eq.~(\ref{eq:f1}) at $\omega=0$ gives $f_1=f_0'(E)H_1$, so a slowly switched-on field leaves $f$ a function of the exact particle energy alone. The particles still move along their orbits, but the mean spatial current of the perturbed halo vanishes in the static frame. Hence $U=0$ and the strictly static closure is exact. For $f_0(E)$, the coefficient in Eq.~(\ref{eq:f1}) remains bounded as $\omega\to i0^+$. Zeros of $\omega_n$ confined to isolated surfaces in phase space therefore do not affect this argument. In an exactly Keplerian potential, however, $\omega_{-1}=0$ on every orbit. That harmonic then gives no response for an isotropic $f_0$, and the static closure fails. We therefore take the slow limit at nonzero precession. The argument holds for even $\ell$. For odd $\ell$ there is an additional $m=0$ harmonic, for which a strictly static field and a very slow one give different responses, and we do not treat it.

The argument also assumes that the distribution fills every direction at a given energy. A black hole captures orbits of low $L$, and the empty loss cone that results makes $f_0$ depend on $L$ even if the remaining orbits are isotropic. The missing orbits then contribute through $\partial_Lf_0$ like any other anisotropy. In the examples of Sec.~\ref{sec:light}, this correction is $4\%$ of the static value for orbits with the energy label $a=10^3\,\MBH$ and $46\%$ for $a=100\,\MBH$. For the extended halos of Sec.~\ref{sec:heavy}, it is negligible and we ignore it.

\subsection{Circular orbits}
Consider next a halo in which every particle is on a circular orbit, with random orbital planes, so that $p_r=0$ \cite{Einstein1939}. Let $\Omega$ and $\kappa$ be the orbital and epicyclic frequencies. Appendix~\ref{app:circular} shows that, for even $\ell$,
\begin{equation}
\begin{split}
U&=-\sqrt{\frac{B}{A}}\,\frac{\dd}{\dd r}\!\left[\rho\,r^2A^{3/2}B^{1/2}c_\ell\,\frac{\dd}{\dd r}\!\left(\frac{h_0}{A}\right)\right],\\
c_2&=\frac{\Omega^2}{2(\kappa^2-\Omega^2)} .
\end{split}
\label{eq:Ucirc}
\end{equation}
The kinetic part of the response cancels the irrotational term $-(\rho+p_t)h_0$ exactly and leaves a total derivative.

\subsection{The halo as a magnetic medium}
Equation~(\ref{eq:h0}) simplifies in terms of $y=h_0/A$. Using the background equations we find, for $U=0$ and any $p_r$ and $p_t$, and also for Eq.~(\ref{eq:Ucirc}),
\begin{equation}
\frac{\dd}{\dd r}\left[A^{3/2}B^{1/2}\,\mu\,\frac{\dd y}{\dd r}\right]=\frac{\ell(\ell+1)}{r^2}\,\frac{A^{3/2}}{B^{1/2}}\,y ,
\label{eq:medium}
\end{equation}
with $\mu=1$ in the first case and $\mu=1+16\pi\rho r^2c_\ell$ in the second. Equation~(\ref{eq:medium}) has the form of source-free magnetostatics in a medium. Since $\mu$ multiplies only the radial gradient, the medium is anisotropic and $\mu$ is best called a radial permeability. With $D\equiv4\pi r^3\rho/M$, where $M=M(r)$, the background equations give
\begin{equation}
\frac{\kappa^2}{\Omega^2}=1+D-\frac{6M}{r},\quad
\mu=1+\frac{2M}{r}\,\frac{D}{D-6M/r}\;\;(\ell=2).
\label{eq:mu}
\end{equation}
The sign of $D-6M/r$ is the sign of $\kappa-\Omega$. This sign determines whether the retrograde precession due to the extended halo or the prograde relativistic precession dominates. It also determines whether $\mu$ is greater or less than 1.

\subsection{Where the static limit fails}
\label{sec:singular}
A halo with regions of both kinds contains two special radii if its density is continuous and $D-6M/r$ takes both positive values and values below $-2MD/r$. One is the orbital resonance $\kappa=\Omega$, where the permeability has a pole. The static equation is regular there, since the flux $\mathcal F=A^{3/2}B^{1/2}\mu y'$ stays finite and $y'=0$. The other is the radius where $\mu=0$, that is, where $D-6M/r=-2MD/r$, and there the equation degenerates. Near it $y'\propto1/\mu$, and $y$ has a logarithmic singularity unless $\mathcal F$ happens to vanish.

These radii move if the field changes at a finite rate. For a slow time dependence the dominant change is $\Omega^2/(\kappa^2-\Omega^2)\to\tfrac12\sum_\pm\Omega^2/[\kappa^2-(\Omega\pm\omega)^2]$ in $c_2$. With $\delta=\kappa-\Omega$ and $g=\Omega MD/r$, near $\kappa=\Omega$ this gives
\begin{equation}
\mu\simeq1+\frac{g\,\delta}{\delta^2-\omega^2},
\label{eq:local}
\end{equation}
which vanishes at $\omega^2=\delta(\delta+g)$. In the reduced quasistatic equation, this is the frequency of disturbances of short radial wavelength, because for $y\propto e^{ik_rr}$ with coefficients frozen, the condition $\mu=-6/(Bk_r^2r^2)$ tends to $\mu=0$ as $k_r\to\infty$. Between the two radii, $-g<\delta<0$ and the frequency is imaginary, which indicates a local short-wavelength instability of cold circular halos that contain both regions, with a growth rate of at most $g/2=\Omega MD/2r$. To establish a global instability, one would have to solve the full field–Vlasov problem with its boundary conditions. We have limited this stability analysis to local disturbances. Whether or not such a global mode exists, the slow-tide limit of a halo that contains both regions cannot be taken through the reduced quasistatic equation. In the same local approximation, and for a tide that grows as $e^{\eta t}$, $\mu$ is positive throughout the halo only when $\eta$ exceeds the largest local growth rate, and below it $\mu$ again has zeros. A spread of eccentricities can regularize the orbital resonance when it spreads the precession rates by much more than $g$ (Sec.~\ref{sec:spike}), provided that there are no collective instabilities and that the zeros of the precession rate are simple.

\subsection{General distributions}
For a general $f_0(E,L)$, integrating by parts over $L$ at fixed position and radial momentum isolates the part that vanishes for isotropic orbits (Appendix~\ref{app:general}). To first order in the change of the metric that the halo's motion induces,
\begin{equation}
\begin{split}
(\ksl-\kst)L_0^5={}&\frac{2}{15}\int\dd\Gamma\;L\,\frac{\partial f_0}{\partial L}\\
&\times\left[\avg{\frac{E\,A\,y^2}{r^2}}_{t}-L\sum_n\frac{|z_n|^2}{\omega_n}\right],
\end{split}
\label{eq:general}
\end{equation}
where $\dd\Gamma$ is the phase-space volume, $\avg{\cdot}_t$ is a time average along the orbit, and $z_n$ is the Fourier amplitude at frequency $\omega_n$ of $(Ay/r^2)\,e^{i\psi}$. The function $y$ is the zeroth-order solution. In a weak field, $y=r^3$ and $z_n$ is the amplitude of the complex position $re^{i\psi}$ in the orbital plane. Equation~(\ref{eq:general}) then becomes
\begin{equation}
\begin{split}
\frac{\ksl}{\kst}&=1+\frac{2}{3\Mh\avg{r^4}}\int\dd\Gamma\;L\frac{\partial f_0}{\partial L}\left(r^4-L\,S\right),\\
S&=\sum_n\frac{|z_n|^2}{\omega_n}.
\end{split}
\label{eq:weak}
\end{equation}
The departure from the static closure is therefore controlled by the dependence of $f_0$ on $L$ at fixed energy, and a boundary of the distribution in $L$, such as a loss cone, contributes to $\partial_Lf_0$. The velocity anisotropy alone does not fix the result, because $S$ is a sum of terms of both signs.

We use these formulas in two expansions. In Sec.~\ref{sec:heavy} the halo has its own Newtonian gravity and may outweigh the hole, and the small parameter is the compactness. In Secs.~\ref{sec:light} and \ref{sec:spike} the background is Schwarzschild and the small parameter is $\Mh/\MBH$.

\section{Halos that outweigh the black hole}
\label{sec:heavy}

\subsection{Constant anisotropy}
\begin{figure*}[t]
\centering
\includegraphics[width=\textwidth]{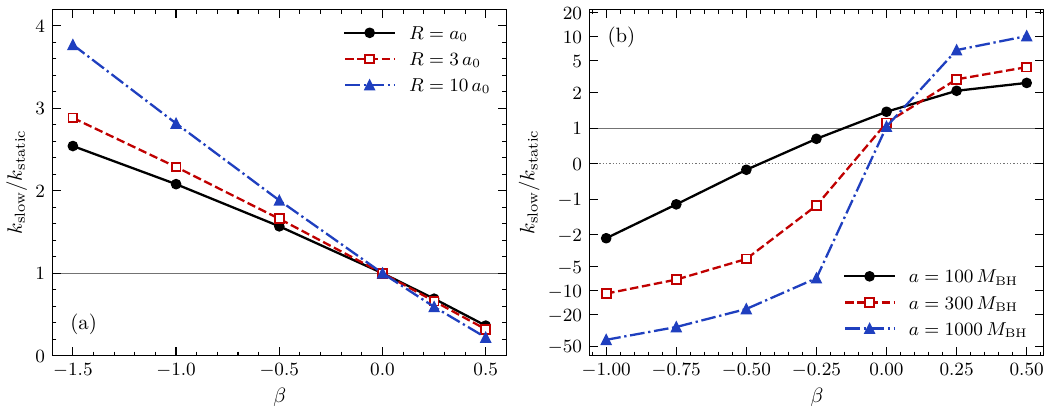}
\caption{Slow-tide Love number as a function of orbital anisotropy. The effect of the anisotropy reverses between the two precession regimes. (a) Weak-field halos that outweigh the black hole, with the outer radius $R$ marked. (b) Light halos around a Schwarzschild black hole, to first order in halo mass, for orbits with $\MBH/2(1-E)$ within 15\% of $a$. The curves do not pass exactly through 1 at $\beta=0$ because orbits that the hole would capture are absent. The vertical scale in (b) is linear between $-2$ and $2$ and logarithmic outside. Lines join computed points, and the thin solid line marks $\ksl=\kst$.}
\label{fig:anisotropy}
\end{figure*}

We take $\MBH\ll\Mh$, neglect the gravity of the hole on the orbits, and work at leading order in compactness. The density is a Hernquist-type profile \cite{Hernquist1990} that falls smoothly to zero at $R$, $\rho\propto r^{-1}(1+r/a_0)^{-3}(1-r^2/R^2)^3$. For $f_0=F(E)L^{-2\beta}$, with $\beta=1-\avg{v_t^2}/2\avg{v_r^2}$ the velocity anisotropy and $v_t^2$ the sum over both tangential directions, Eq.~(\ref{eq:weak}) gives
\begin{equation}
\frac{\ksl}{\kst}=1-\frac{4\beta}{3}(1-\lambda),\qquad \lambda=\frac{\avg{L\,S}}{\avg{r^4}} .
\end{equation}
As Fig.~\ref{fig:anisotropy}(a) and Table~\ref{tab:beta} show, radial bias lowers the Love number and tangential bias raises it. With $\Psi$ and $\varepsilon$ the potential and the binding energy measured from the edge, $F$ follows from
\begin{equation}
\rho=\frac{(2\pi)^{3/2}\,\Gamma(1-\beta)}{2^{\beta}\,\Gamma(\tfrac32-\beta)}\,r^{-2\beta}\int_0^{\Psi}(\Psi-\varepsilon)^{1/2-\beta}F(\varepsilon)\,\dd\varepsilon
\end{equation}
by an Abel inversion. All the distribution functions that we use are positive and reproduce the mass and $\avg{r^4}$ of the density. The case $\beta=0.5$ is the most radial one that a central $r^{-1}$ cusp allows \cite{AnEvans2006}. We have not tested the stability of these models.

\begin{table}[t]
\caption{$\ksl/\kst$ for halos that outweigh the black hole, at leading order in compactness.}
\label{tab:beta}
\begin{ruledtabular}
\begin{tabular}{lccc}
 & $R=a_0$ & $R=3a_0$ & $R=10a_0$\\
\colrule
\multicolumn{4}{l}{\emph{Constant anisotropy}}\\
$\beta=+0.5$ & 0.36 & 0.32 & 0.22\\
$\beta=+0.25$ & 0.69 & 0.66 & 0.59\\
$\beta=0$ & 1 & 1 & 1\\
$\beta=-0.5$ & 1.57 & 1.66 & 1.88\\
$\beta=-1$ & 2.08 & 2.29 & 2.82\\
$\beta=-1.5$ & 2.54 & 2.88 & 3.77\\
\multicolumn{4}{l}{\emph{Anisotropy rising outward}}\\
Osipkov--Merritt, $\beta(R)=0.27$ & 0.86 & 0.85 & 0.81\\
Osipkov--Merritt, $\beta(R)=0.5$ & 0.69 & 0.66 & 0.58\\
Early rise & 0.84 & 0.52 & 0.29\\
\end{tabular}
\end{ruledtabular}
\end{table}

\subsection{Anisotropy that rises outward}
Simulated halos are nearly isotropic at the center and mildly radial farther out. Averaged profiles of cluster halos level off near $\beta\simeq0.27$ \cite{Lemze2012}, and other simulations give about $0.5$ in the outskirts \cite{Hansen2006}. We consider two families. The first is that of Osipkov and Merritt \cite{Merritt1985}, with $\beta=r^2/(r^2+r_a^2)$. In the second, which we call ``early rise'', half of the density is isotropic and half is an Osipkov--Merritt component with $r_a=a_0$. Both components are positive. Integrating $f_0$ over velocities reproduces the density to within 2 parts in $10^5$. The anisotropy of this model, computed from the summed pressures of the two parts, rises within about one scale radius and levels off near $0.45$ for $R=3a_0$ and near $0.5$ for $R=10a_0$. 
For these models, $k_{\mathrm{slow}} / k_{\mathrm{static}}$ ranges from $0.29$ to $0.86$ (Table~\ref{tab:beta}, lower rows). To estimate the ratio, we average $\beta(r)$ with weight $\rho r^6$ and evaluate the constant-$\beta$ result at that average. This reproduces the entries to within 10\%, except for the early rise at $R=10a_0$, where the average, $0.53$, lies outside the range that a constant $\beta$ allows. We have observed this trend only in the models tested here and have no general proof.

\subsection{Circular orbits}
The purely circular halo is the extreme tangential case. At leading order
\begin{equation}
\frac{\ksl}{\kst}=1+12\avg{c_2}_4,\qquad \avg{X}_4\equiv\frac{\int X\,r^4\,\dd m}{\int r^4\,\dd m},
\label{eq:circweak}
\end{equation}
where $\dd m=4\pi\rho r^2\dd r$, so that the mass average is weighted by $r^4$. For a Hernquist profile without the smooth edge, cut off sharply at $R/a_0=1$, $3$ and $10$, this ratio is $6.5$, $11.2$ and $27.2$. It increases because the outer edge is close to the resonance $\kappa\simeq\Omega$. A smooth edge would take $D$ through $6M/r$ at very low density, so the exactly circular case with a smooth edge meets the singularity of Sec.~\ref{sec:singular}.

\subsection{Range of the slow-tide limit}
\begin{figure*}[t]
\centering
\includegraphics[width=\textwidth]{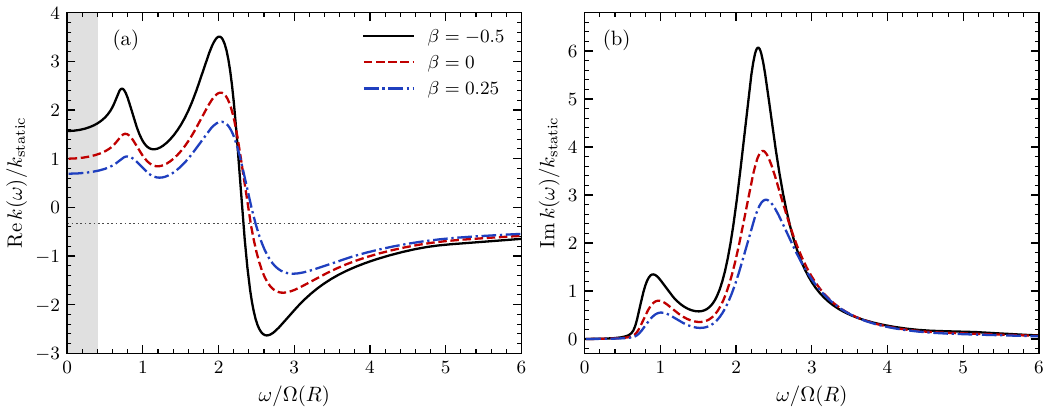}
\caption{Love number for $R=a_0$ as the tidal frequency rises through the orbital resonances, from the slow-tide value toward the irrotational one. (a) Real part and (b) imaginary part of $k(\omega)/\kst$. The shaded band marks $\omega<0.41\,\Omega(R)$, where the modulus of the complex difference obeys $|k(\omega)-\ksl|<0.1\,\ksl$ for $0\le\beta\le0.5$. The dotted line is the irrotational value $-1/3$. Resonances are smoothed by setting $\mathrm{Im}\,\omega=0.05\,\mathrm{Re}\,\omega$, which lowers the peaks.}
\label{fig:frequency}
\end{figure*}

For any frequency, Eq.~(\ref{eq:f1}) gives
\begin{equation}
\begin{split}
k(\omega)L_0^5={}&\kirr L_0^5+\frac{2}{15}\int\dd\Gamma\,L^2\\
&\times\sum_n|z_n|^2\,\frac{\omega_n\left(-\omega_n\partial_Ef_0-\partial_Lf_0\right)}{\omega_n^2-\omega^2}.
\end{split}
\label{eq:kw}
\end{equation}
This is the response of the orbits to a tide with the static spatial shape, and it is a Love number in the near zone, $\omega R\ll1$. The dynamical response and absorption of the hole itself \cite{Chakraborty2025dyn} and the matching to waves far away are left out. At $\omega=0$ Eq.~(\ref{eq:kw}) reproduces Eq.~(\ref{eq:weak}). For $\omega$ much larger than all the $\omega_n$ that matter, but still with $\omega R\ll1$, the sum vanishes and $k\to\kirr$, so the irrotational closure is approached at high frequency. Such a window exists because the orbits are slow. Figure~\ref{fig:frequency} shows the behavior in between, where orbits resonate with the tide. In the convention $e^{-i\omega t}$, the positive $\mathrm{Im}\,k$ of the models shown means that they absorb energy, which need not hold for every anisotropic $f_0$.

For constant $\beta$ between $0$ and $0.5$, the complex $k(\omega)$ differs from its slow value by less than 10\% in modulus for $\omega/\Omega(R)$ below $0.41$, $0.36$ and $0.22$ at $R/a_0=1$, $3$ and $10$. The $\ell=2$ axial tide of a companion on a circular orbit has $\omega$ equal to the orbital frequency, so for a companion as massive as the whole system, the separation must exceed $2.3R$, $2.5R$ and $3.5R$. We computed twelve constant-$\beta$ cases, with $\beta=-0.5$, $0$, $0.25$ and $0.5$ at each of the three radii. In all of them the real part of $k$ is positive for every circular companion orbit outside the halo, and the negative irrotational sign appears only at higher frequencies, above about $2.3\,\Omega(R)$.

The resonances are smoothed with $\mathrm{Im}\,\omega=0.05\,\mathrm{Re}\,\omega$. The 10\% limits remain unchanged when we reduce $\mathrm{Im}\,\omega$ to $0.005\,\mathrm{Re}\,\omega$ and refine the grid of orbits. The peak heights in Fig.~\ref{fig:frequency} are more sensitive to smoothing. The peak of $\mathrm{Im}\,k$ near $2.3\,\Omega(R)$ rises from $6.1$ to $9.8\,\kst$ for $\beta=-0.5$ and from $3.8$ to $5.4\,\kst$ for $\beta=0$.

\subsection{High-frequency gravitational waves}
For ringdown the opposite limit is of interest, that of a gravitational wave with $\omega\gg\Omega,\kappa$ and a wavelength short compared with the scale on which the background varies. Then $\omega R$ need not be small, and radial gradients are of order $\omega$. The $r$-$A$ Einstein equation gives $r^2(h_0/r^2)'=-i\omega h_1$ at leading order, and with this Eq.~(\ref{eq:Xcirc}) gives $X\to-h_1$. (At fixed $h_0$, $h_1$ and $h_0'$, as in a tide, $X$ would instead vanish as $1/\omega$.) For circular orbits we also find $U\to-(\rho+p_t)h_0$ and, at leading order in compactness,
\begin{equation}
\tau\to\frac{2i\,p_t\,h_0}{\omega}.
\label{eq:tau}
\end{equation}
The velocities are irrotational. Both closures, however, omit the shear stress, which enters the wave equation at the same order as the other pressure terms. Appendix~\ref{app:waves} derives the resulting potential,
\begin{equation}
V=A\left[\frac{\ell(\ell+1)}{r^2}-\frac{6M}{r^3}+4\pi(\rho+4p_t)\right],
\label{eq:V}
\end{equation}
which is the potential of the strictly static closure. The irrotational potential lacks the term $16\pi Ap_t$. Equation~(\ref{eq:V}) holds for circular orbits in a smooth background and for every $\ell\ge2$. Its background terms are exact, but the kinetic term in $p_t$ is derived at high frequency and at leading order in compactness, with relative corrections of order $(\Omega r)^2$. A sharp edge would need matching conditions. For $p_t\ll\rho$, the difference between the two potentials is of higher order in the compactness, so we expect the leading redshift of the quasinormal frequencies found in Ref.~\cite{ZhaoPani2026} to be unchanged. We have not computed the frequencies.

\section{Light halos and relativistic precession}
\label{sec:light}

\subsection{Circular orbits in full general relativity}
We integrate Eq.~(\ref{eq:medium}) for shells between $10\,\MBH$ and $30\,\MBH$ with $\rho\propto r^{-7/3}$ and sharp edges. The inner edge lies outside the innermost stable circular orbit of the hole. The results are listed in Table~\ref{tab:compact}. In a light shell $D<6M/r$ everywhere, so relativistic precession dominates, and the Love number is negative, with a magnitude more than twenty times that of the static value. In the limit of vanishing shell mass and large radius, $c_2\to-r/(12\MBH)$ and
\begin{equation}
\frac{\ksl}{\kst}\simeq1-\avg{\frac{r}{\MBH}}_{\!4}=1-\frac{\int r^5\,\dd m}{\MBH\int r^4\,\dd m},
\end{equation}
with the weighting of Eq.~(\ref{eq:circweak}). For the profile of Table~\ref{tab:compact} the weighted mean radius is $24.8\,\MBH$, and the plain mass average is $19.4\,\MBH$. The expression is asymptotic and is not exact at these radii.
For a heavy shell, the precession due to the halo dominates and the ratio is large and positive. For $\Mh=0.3\,\MBH$ the shell contains both regions, with $\mu=0$ at $24.4\,\MBH$ and $\kappa=\Omega$ at $26.6\,\MBH$, and we found no regular static response. For a tide that grows as $e^{\eta t}$ the ratio is $-2.2$, $-7.0$, $-18$, $-47$ and $-127$ for $\eta/\Omega=0.1$, $0.05$, $0.02$, $0.01$ and $0.007$, with $\Omega$ taken at $24.4\,\MBH$. The ratio does not settle before $\eta$ reaches the largest local growth rate, $0.0064$ in the same units, where the first zero of $\mu$ appears (Sec.~\ref{sec:singular}). These runs show how sensitive the result is to the switch-on, but they do not by themselves determine the limit $\eta\to0$.

\begin{table}[t]
\caption{Circular-orbit shells from $10\,\MBH$ to $30\,\MBH$ in full general relativity. The second column is the strictly static value in units of its weak-field form, Eq.~(\ref{eq:kstat}). For $\Mh=0.3\,\MBH$ the static equation is singular inside the shell.}
\label{tab:compact}
\begin{ruledtabular}
\begin{tabular}{ccc}
$\Mh/\MBH$ & $\kst\,/\,(\Mh\avg{r^4}/5L_0^5)$ & $\ksl/\kst$\\
\colrule
0.0001 & 0.916 & $-21.9$\\
0.03 & 0.913 & $-25.3$\\
0.1 & 0.906 & $-38.0$\\
0.3 & 0.887 & none found\\
1 & 0.819 & $+22.7$\\
3 & 0.634 & $+13.5$\\
\end{tabular}
\end{ruledtabular}
\end{table}

\subsection{Mixed orbits}
To first order in halo mass, and to all orders in $\MBH/r$, Eq.~(\ref{eq:general}) applies with the Schwarzschild solution $y=r^3$, which is exact. We evaluate it for $f_0=F(E)L^{-2\beta}$ with energies in a narrow band about $a$, where $a=\MBH/2(1-E)$ labels the energy and equals the semi-major axis when the orbit is Newtonian. Bound orbits exist only above the capture threshold
\begin{equation}
L_{\rm cap}^2=\frac{\MBH r_u^2}{r_u-3\MBH},\qquad E^2=\frac{(r_u-2\MBH)^2}{r_u(r_u-3\MBH)},
\end{equation}
where $r_u$, between $4\MBH$ and $6\MBH$, is the radius of the unstable circular orbit. We multiply $f_0$ by $x^2(3-2x)$ with $x=(L/L_{\rm cap}-1)/0.1$, limited to $0\le x\le1$, so that it rises smoothly from zero at $L_{\rm cap}(E)$ to its full value at $1.1\,L_{\rm cap}(E)$. The derivative of this factor is part of $\partial_Lf_0$. The dependence on $\beta$, shown in Fig.~\ref{fig:anisotropy}(b), is now reversed. For $\beta=0.25$ the ratio is $2.1$, $2.9$ and $6.8$ at $a/\MBH=100$, $300$ and $1000$, and for $\beta=-0.5$ it is $-0.17$, $-4.0$ and $-17$.

The choice of capture cut affects these ratios appreciably only at small radii. Cuts from $L=4\MBH$ to $5\MBH$, from $4\MBH$ to $4.5\MBH$, and from $L_{\rm cap}$ to $1.03\,L_{\rm cap}$ change these ratios by less than 3\% at $a\ge300\,\MBH$. At $a=100\,\MBH$ and $\beta=-0.5$, they give values from $-0.31$ to $-0.04$, all negative but some of them close to zero, so the magnitude there depends on how capture is modeled. Other models of capture could differ. For an isotropic distribution with a loss cone, the corresponding ratios are $1.46$, $1.15$, and $1.04$ at $a/M_{\mathrm{BH}} = 100$, $300$, and $1000$, respectively.

A single term, the $n=-1$ harmonic, accounts for the large values of $\ksl/\kst$. In a nearly Keplerian potential $\omega_{-1}=\Omega_\psi-\Omega_r$ is the slow apsidal precession rate, equal to $3\MBH^{3/2}/[a^{5/2}(1-e^2)]$ for relativistic precession, and $z_{-1}=-\tfrac32ae$. The tide acts on a slowly precessing ellipse for many orbits, much as slow precession enhances relaxation in near-Keplerian stellar systems \cite{RauchTremaine1996}. If we keep this term alone, for constant $\beta$ and without capture, we find
\begin{equation}
\begin{split}
\frac{\ksl}{\kst}&\simeq1+\frac{4\beta(1-\beta)}{(5-2\beta)(7-2\beta)}\,\frac{a}{\MBH\,D_\beta},\\
D_\beta&=1+\frac{5}{2-\beta}+\frac{15}{4(2-\beta)(3-\beta)},
\end{split}
\label{eq:kepler}
\end{equation}
where $D_\beta$ is the average of $1+5e^2+\tfrac{15}{8}e^4$ over the shell. Equation~(\ref{eq:kepler}) is the leading term in $a/\MBH$, and the other harmonics and higher-order precession change the constant term. At $a=1000\,\MBH$ it gives $6.5$ for $\beta=0.25$ and $-17.2$ for $\beta=-0.5$, close to the full results. In the circular limit $\beta\to-\infty$ it becomes $1-a/\MBH$, in agreement with the previous subsection. The enhancement requires the tide to be slower than the precession, $\omega\lesssim3(\MBH/a)\,\Omega(a)$, which is much more restrictive than $\omega\ll\Omega$.

\section{Dark matter spikes}
\label{sec:spike}

\subsection{Precession in a truncated spike}
A black hole that grows slowly in a cusp $\rho\propto r^{-\gamma_0}$ produces a spike $\rho_0\propto r^{-\gamma}$ with $\gamma=(9-2\gamma_0)/(4-\gamma_0)$ \cite{GondoloSilk1999,Sadeghian2013}. For $\gamma_0=1$, $\gamma=7/3$. For an untruncated power law, the two precession rates of nearly circular orbits cancel at the radius $r_t$ defined by
\begin{equation}
4\pi\rho_0(r_t)\,r_t^4=6\MBH^2 .
\label{eq:rt}
\end{equation}
We use $r_t$ as our unit of length. Its value reflects the inner density normalization of the spike. In a truncated spike, the transition occurs at a different radius, because the absence of orbits near the outer edge reduces the density and hence the contribution of the spike to the precession.

Let the spike end at an outer radius $R$, and let $\rho(r)=q(r/R)\,\rho_0(r)$ be the density made by the orbits that remain, with $q\to1$ at the center. We take the spike mass $\Mh(<r)$ inside the orbit to be much less than $\MBH$, but keep the precession that it causes, which competes with the small relativistic one. For a Kepler ellipse with semi-major axis $a$ and $l^2=1-e^2$, the first-order precession due to the force $-\Mh(<r)/r^2$ of the spike is $-(4\pi/na^4l^2)\avg{\rho\,r^4\sin^2\theta}_\theta$, where $n$ is the mean motion and the average is uniform in the true anomaly $\theta$. Adding the relativistic term,
\begin{equation}
\begin{split}
\omega_{-1}&=\frac{3\MBH^{3/2}}{a^{5/2}l^2}\left[1-\left(\frac{R}{r_t}\right)^{4-\gamma}K(a,l)\right],\\
K&=2\avg{q(r/R)\left(\frac rR\right)^{4-\gamma}\sin^2\theta}_{\!\theta}.
\end{split}
\label{eq:K}
\end{equation}
Since $2\avg{\sin^2\theta}_\theta=1$, $K$ is never larger than $Q_{\rm max}$, the maximum of $q(x)\,x^{4-\gamma}$. It follows that precession cannot cancel anywhere if $R/r_t<Q_{\rm max}^{-1/(4-\gamma)}$. The exact threshold is $K_{\rm max}^{-1/(4-\gamma)}$, where $K_{\rm max}\le Q_{\rm max}$ is the maximum of $K$ over the allowed orbits, which we find numerically on a grid in $a$ and $e$.

With this precession, the slow-precession term gives for the whole spike
\begin{equation}
\begin{split}
&\frac{\ksl}{\kst}\simeq1-\frac{1}{2\MBH}\\
&\times\frac{\displaystyle\mathrm{P}\!\!\iint a^{\,7-\gamma}\,\frac{\partial\ln f_0}{\partial\ln l}\,\frac{l^3(1-l^2)}{1-(R/r_t)^{4-\gamma}K}\,F_{\rm c}\,l\,\dd l\,\dd a}
{\displaystyle\iint a^{\,6-\gamma}\left(1+5e^2+\tfrac{15}{8}e^4\right)F_{\rm c}\,l\,\dd l\,\dd a} ,
\end{split}
\label{eq:pv}
\end{equation}
where $f_0\propto a^{3/2-\gamma}F_{\rm c}(a,l)$ and $F_{\rm c}$ includes the cut.

In the limit $\omega\to0$ of Eq.~(\ref{eq:kw}), with $\omega\to\omega+i0^+$, the terms at $\pm\omega$ combine to a principal value and their imaginary parts cancel. The limit is finite if the zeros of $\omega_{-1}$ are simple. In the models below we find that $K$ numerically has no stationary point among the occupied orbits with $l<1$, so the zeros of $\omega_{-1}$ form a smooth curve in the $(a,l)$ plane. This curve can end on the circular orbits $l=1$, where the derivative of a cut in apocenter diverges as $(1-l)^{-1/2}$. Together with the factor $1-l^2$ in the numerator and a simple zero of the denominator, this leaves at most a singularity of the form $(1-l)^{-1/2}$, which is integrable. We regularize the principal value by replacing $1/x$, where $x=1-(R/r_t)^{4-\gamma}K$ is the denominator in Eq.~(\ref{eq:pv}), with $x/(x^2+\epsilon^2)$. The radii quoted below change by less than $0.002\,r_t$ for $\epsilon$ from $2\times10^{-3}$ to $5\times10^{-4}$ and when the grid of orbits is made twice as fine in both directions. The position of the steepest feature is better constrained than its amplitude (Sec.~\ref{sec:results}). In a potential that is exactly Keplerian, $\omega_{-1}=0$ for all orbits, and there is no such limit.

Equation~(\ref{eq:pv}) is a first-order response, in which the orbits feel the tidal field of the zeroth-order solution. The feedback measured by $g$ in Eq.~(\ref{eq:local}) shifts the resonance by about $\Omega MD/r=6\Omega\MBH^2/r_t^2$ at $r_t$, less than the spread of precession rates, of order $3\Omega\MBH/r_t$, by a factor of about $2\MBH/r_t\sim10^{-4}$. By this estimate the feedback is small, unlike for circular orbits, but the estimate does not bound the response operator or exclude collective modes.

\subsection{Orbits of an adiabatic spike}
Adiabatic growth conserves the radial action $J_r$ and the angular momentum of each particle. An isotropic cusp with $f_0\propto\mathcal E^{-(6-\gamma_0)/(4-2\gamma_0)}$, where $\mathcal E$ is the energy above the center of the initial potential, therefore maps to $f_0\propto a^{3/2-\gamma}F(l)$ in the final potential, and we compute $F$ numerically. For $\gamma_0=1$, the phase-space density of circular orbits exceeds that of orbits with $l=0.5$ by a factor of $1.72$. The anisotropy, averaged over the orbits of a given semi-major axis, is $\beta\simeq-0.28$ at every $a$. Goodman and Binney \cite{GoodmanBinney1984} and Quinlan \emph{et al.}\ \cite{Quinlan1995} found tangential bias of this kind, and the latter note that in models with cusps it reaches the center. Xiong and Li \cite{XiongLi2026} computed the equilibrium stress-energy tensor of an adiabatically grown spike from its distribution function, including the pressures due to noncircular orbits.

We consider two ways of truncating the spike. In both cases $R$ denotes the largest radius reached by an orbit. The \emph{energy cut} keeps all orbits with $a<R/2$. The \emph{spatial cut} multiplies $F$ by $x^2(3-2x)$ with $x=[R-a(1+e)]/wR$, limited to $0\le x\le1$, so that no orbit reaches beyond $R$ and the cut begins at an apocenter of $(1-w)R$. We use $w=0.1$ unless stated otherwise. Since this factor depends on $L$ at fixed energy, it enters $\partial_Lf_0$. It removes eccentric orbits near the edge, which adds tangential bias where the Love number is most sensitive.

\begin{figure*}[t]
\centering
\includegraphics[width=\textwidth]{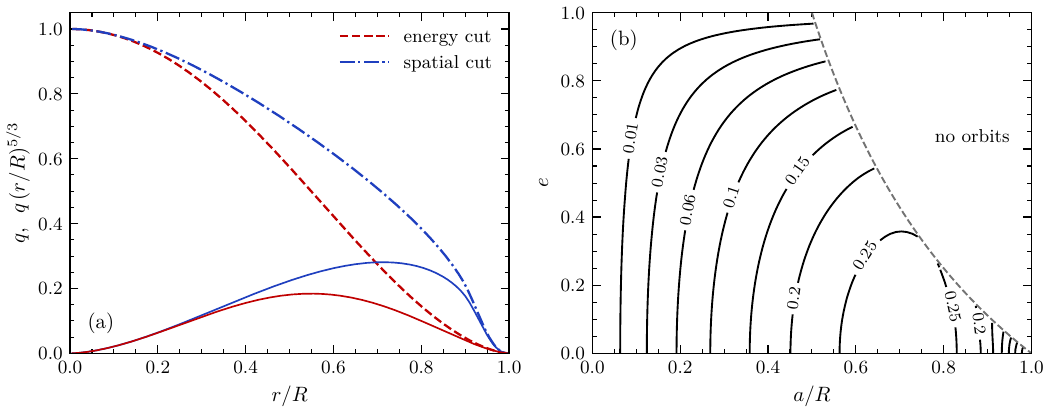}
\caption{Density and precession of a truncated spike with $\gamma=7/3$. (a) Density relative to the continued power law, $q$ (upper pair, dashed and dash-dotted), and $q\,(r/R)^{5/3}$ (lower pair, thin solid lines), whose maximum bounds the retrograde precession. (b) Contours of $K$, Eq.~(\ref{eq:K}), for the spatial cut with $w=0.1$. The retrograde precession due to the spike is $K\,(R/r_t)^{5/3}$ times the relativistic one. No orbits lie beyond the dashed line $a(1+e)=R$.}
\label{fig:edge}
\end{figure*}

Figure~\ref{fig:edge} shows the truncated density profile and its contribution to the apsidal precession. The density deficit extends well inside the truncation radius. At $r=R/2$, the density is $0.57$ of the untruncated power-law density for the energy cut and $0.71$ for the spatial cut. The corresponding masses enclosed within $R$ are $0.65$ and $0.73$ of the mass that the untruncated profile encloses within the same radius. For the spatial cut $K_{\rm max}=Q_{\rm max}=0.281$, reached on a circular orbit at $0.71R$, and cancellation is impossible for $R<2.14\,r_t$. For the energy cut $Q_{\rm max}=0.184$ gives the bound $2.76\,r_t$, but the largest $K$ on an allowed orbit is $0.181$, on the circular orbit at $a=R/2$, so the threshold is $2.79\,r_t$. The threshold of the spatial cut becomes $2.09$ and $2.42\,r_t$ for $w=0.05$ and $0.3$.

\subsection{Results}
\label{sec:results}
\begin{figure*}[t]
\centering
\includegraphics[width=\textwidth]{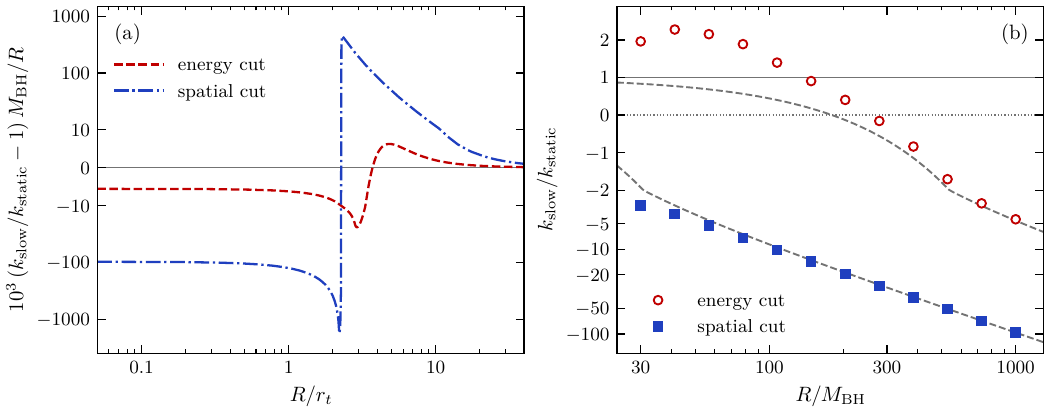}
\caption{Slow-tide Love number of an adiabatic dark matter spike with $\gamma=7/3$ for the energy and spatial cuts. (a) Deviation from the static closure against the outer radius $R$, from Eq.~(\ref{eq:pv}), with the precession caused by the truncated density itself. The vertical scale is linear between $-10$ and $10$ and logarithmic outside. (b) Spikes with $R\ll r_t$, computed in full relativity to first order in the spike mass. For the energy cut, $R$ stands for twice the largest $\MBH/2(1-E)$, which need not be exactly the largest radius that a geodesic reaches. Dashed lines are the slow-precession limits, Eq.~(\ref{eq:slopes}). The vertical scale is linear between $-2$ and $2$ and logarithmic outside.}
\label{fig:spike}
\end{figure*}

Figure~\ref{fig:spike}(a) shows the deviation from the static closure, which follows the same pattern for both cuts. While relativistic precession dominates on every orbit, the slow-precession term is negative, because $f_0$ increases with $l$. As the first orbits approach cancellation of the two precession rates, this term increases in magnitude and then changes sign. At large $R$ it is positive and decreases with increasing $R$. For the energy cut, the Love number equals the static one at $R=3.72\,r_t$, with a range of $3.69$ to $3.75\,r_t$ for $\gamma_0$ between $0.5$ and $1.5$. For the spatial cut this happens at $R=2.28\,r_t$, with a range of $2.27$ to $2.29\,r_t$ for the same $\gamma_0$ and of $2.20$ to $2.65\,r_t$ for $w$ from $0.05$ to $0.3$. The change is steep for the spatial cut. In units of $R/\MBH$, the deviation has a minimum of $-1.8$ at $2.22\,r_t$ and reaches about $+0.5$ at $2.3\,r_t$. For $\epsilon$ between $2\times10^{-3}$ and $5\times10^{-4}$, and for grids of $1200\times1000$, $2400\times2000$ and $4800\times4000$ orbits in $a$ and $\arcsin l$, the minimum ranges from $-1.72$ to $-1.81$ and the value at $2.3\,r_t$ from $0.42$ to $0.47$. The deviation changes sign only once between $2.15$ and $2.5\,r_t$ in all these cases. These ranges describe finite values of $\epsilon$ and are not bounds on the principal value itself.

Well inside $r_t$, the contribution of the spike's gravity to the apsidal precession is negligible, and
\begin{equation}
\frac{\ksl}{\kst}-1\simeq-0.0056\,\frac{R}{\MBH}\quad\text{or}\quad-0.097\,\frac{R}{\MBH}
\label{eq:slopes}
\end{equation}
for the energy cut and the spatial cut, respectively. The first is $-0.011\,a_{\rm max}/\MBH$ in terms of the largest semi-major axis, and the second varies from $-0.089$ to $-0.100$ for $w$ from $0.3$ to $0.05$. At equal $R$ and equal inner density, $\kst L_0^5$ is $2.0$ times larger for the spatial cut, which keeps more mass near the edge, and $(\ksl-\kst)L_0^5$ is $35$ times larger. These factors depend on the shape of the edge and are not universal. At $R\sim r_t$ the deviation is of order $10^2$ to $10^5$. The radius at which $\ksl$ vanishes therefore lies very close to the radius at which the correction vanishes, $\ksl=\kst$, although the two conditions are distinct.

Figure~\ref{fig:spike}(b) shows the inner part in full relativity, with captured orbits absent and the gravity of the spike neglected. Here the energy cut keeps $\MBH/2(1-E)<R/2$, so $R$ is a nominal outer radius set by the energy, and the spatial cut uses the larger turning point of the geodesic. The spatially cut spike has a negative Love number at every radius shown, and at $R=1000\,\MBH$ it is $-97$ times the static value. For the energy cut, the ratio is above 1 for $R\lesssim140\,\MBH$, a limit that depends on the capture cut. It becomes negative at $R\simeq260\,\MBH$ and is $-4.4$ at $R=1000\,\MBH$.

\subsection{Astrophysical scales}
For the spike model of Eda \emph{et al.}\ \cite{Eda2015}, with $\MBH=10^3M_\odot$, $\rho=226\,M_\odot\,{\rm pc}^{-3}$ at $0.54$~pc and $\gamma=7/3$, Eq.~(\ref{eq:rt}) gives $r_t=2.4\times10^{-6}$~pc, or $5.0\times10^4\,\MBH$. For Sgr~A*, stellar orbits limit the extended mass between the pericenter and apocenter of S2, $0.6$ and $9.4$~mpc, to about $1200\, M_\odot$ at $1\sigma$ \cite{Gravity2024}. If all of that mass, which must also include stars and remnants, belonged to a continued $\gamma=7/3$ power law around a $4.3\times10^6M_\odot$ black hole, $r_t$ would be $6.9$~mpc, or $3.3\times10^4\,\MBH$. A lighter spike has a larger $r_t$. The inner density sets these reference values of $r_t$. Neither estimate measures the truncation radius. In both systems, radii of up to thousands of $\MBH$ are well inside the relativistic regime.

A negative Love number is nevertheless not easily observed. The spike of Ref.~\cite{Eda2015} extends to about $2\times10^5\,r_t$ and holds about $670\, M_\odot$, so its outer orbits are not nearly Keplerian and it joins on to a larger halo. Its total Love number is dominated by the outer part, where the halo controls the precession, and we expect it to be positive. In our models, a negative value occurs in an interval of $R$, whose upper end lies between $2.2$ and $3.7\,r_t$, depending on the edge and the cusp, and whose lower end is set by capture. The tide must also be slower than the precession of the orbits that dominate the response. Well inside $r_t$, where relativistic precession dominates, this requires a light companion to be at a separation of at least about $(R/3\MBH)^{2/3}R$, which is $48R$ for $R=1000\,\MBH$. The estimate fails near the cancellation of the precession, where some orbits precess more slowly than any given tide. The response must then be calculated at finite frequency or for a finite switch-on time. The principal value in Eq.~(\ref{eq:pv}) need not describe the response excited by a companion. The $\ell=2$ axial tide of such a companion has the orbital frequency itself, not twice that frequency as in the electric case. For tides faster than the precession but slower than the orbits, the slow-precession term drops out, and the ratio is $1.34$ for an energy-cut adiabatic spike. A companion orbiting inside the spike would be a separate problem, since matter on both sides of it responds and the spike itself can be reshaped \cite{Kavanagh2020}. We have not estimated the effect on a gravitational-wave signal and therefore make no claim about its observability.

\section{Electric-type tides on a light halo}
\label{sec:electric}

We compare the slow responses of the same halo to axial and electric-type (polar) tides to distinguish general features of the kinetic response from those that depend on parity. Polar Love numbers of a black hole in a halo have been computed with a fluid closure \cite{Chakraborty2025}, and Refs.~\cite{ZhaoPani2026, DOnofrio2026} name the polar sector as the next step. For stellar systems without a black hole, the slow response of isotropic orbits was derived by Murali and Tremaine \cite{MuraliTremaine1998}. Here we give only the simplest case that involves a black hole and anisotropic orbits: $\ell=2$, a weak field, and a halo so light that its own gravity is negligible.

\subsection{Slow response}
Outside the halo we write the total quadrupole potential as
\begin{equation}
\Phi_1\propto\left(r^2+2k^{E}L_0^5\,r^{-3}\right)Y_{2m}.
\end{equation}
The applied part, $r^2Y_{2m}$, is the source of the first-order response. From here on $m$ denotes the harmonic in the orbital plane, as in Sec.~\ref{sec:setup}, and not the azimuthal number of the external tide. The in-plane harmonics are $m=0$ and $m=\pm2$, with weights $1/4$ and $3/8$ each after averaging over orientations. At a frequency $m\Omega_\psi+n\Omega_r\ne0$, the slow limit of the retarded response has the coefficient
\begin{equation}
\left(\frac{\partial f_0}{\partial E}\right)_{\!L}+\frac{m}{m\Omega_\psi+n\Omega_r}\left(\frac{\partial f_0}{\partial L}\right)_{\!E},
\end{equation}
and a harmonic whose frequency is identically zero gives no response if $f_0$ does not depend on $L$ or if $m=0$. The harmonics $(2,n)$ and $(-2,-n)$ contribute equally to the $L$ derivative, with total weight $2\times\tfrac38\times2=\tfrac32$. The exterior solution of Poisson's equation supplies a factor $-4\pi/5$ and the average over orientations a factor $1/4\pi$. The result is
\begin{equation}
\begin{split}
2k^{E}_{\rm slow}L_0^5={}&-\frac15\int\dd\Gamma\,\biggl\{\frac{\partial f_0}{\partial E}\left[\avg{r^4}_t-\tfrac14\avg{r^2}_t^2\right]\\
&+\frac32\,\frac{\partial f_0}{\partial L}\sum_n\frac{|Z_n|^2}{2\Omega_\psi+n\Omega_r}\biggr\},
\end{split}
\label{eq:electric}
\end{equation}
where $Z_n$ is the Fourier amplitude of $r^2e^{2i\psi}$ along the orbit and $E$ is now the Newtonian energy. The partial derivatives are taken at fixed $L$ and at fixed $E$. As the strictly static comparison for an isotropic halo, we use $f_1=f_0'(E)\,\Phi_1$, which lacks the term $\avg{r^2}_t^2$. For an anisotropic $f_0$, this is not the general static solution.

This term comes from the $m=n=0$ harmonic, which has zero frequency. A slow tide cannot change the distribution through this harmonic, whereas a strictly static solution includes it. The two responses therefore differ even for isotropic orbits, unlike the axial case with even $\ell$. 

For an isotropic halo without capture, we first take the slow-tide limit at nonzero apsidal precession and then evaluate the orbital moments for Keplerian orbits. Averaged over $L$ at fixed energy, $\avg{r^4}_t$, $\avg{r^2}_t^2$ and $|Z_{-2}|^2$ are $33/8$, $13/4$ and $25/12$ in units of $a^4$, so for any $f_0(E)$ the ratio is
\begin{equation}
\frac{k^{E}_{\rm slow}}{k^{E}_{\rm static}}=\frac{53}{66}\simeq0.80 .
\label{eq:electriciso}
\end{equation}
This result assumes that the tide varies slowly compared with the precession of the orbits that contribute. In an exactly Keplerian potential, the harmonics $(m,n)=(2,-2)$ and $(-2,2)$ also have zero frequency on every orbit, and the bracket in Eq.~(\ref{eq:electric}) loses a further $\tfrac34|Z_{-2}|^2$. In the exactly Keplerian case, the ratio is $14/33\simeq0.42$. It approaches the same value when the tide varies slowly compared with the orbital motion but rapidly compared with the precession of the contributing orbits.

\subsection{Effect of anisotropy}
Near a black hole, the $n=-2$ harmonic is slow. Its frequency is $2\omega_{-1}$, twice the apsidal precession rate, and $Z_{-2}=\tfrac52a^2e^2$ at leading Keplerian order. For $f_0=F(E)L^{-2\beta}$ in a narrow band of energy, with relativistic precession, this term alone gives
\begin{equation}
\begin{split}
k^{E}_{\rm slow}&\simeq c_\beta\,\frac{\Mh}{\MBH}\,\frac{a}{\MBH},\\
c_\beta&=\frac{5\beta(1-\beta)}{(3-2\beta)(5-2\beta)(7-2\beta)},
\end{split}
\label{eq:electricslope}
\end{equation}
with $L_0=a$. The sign is that of $\beta$, as in Eq.~(\ref{eq:kepler}). For each fixed $\beta<0$, this term favours a negative electric Love number, and it determines the sign once $|c_\beta|a/\MBH$ exceeds the contribution of the other harmonics, provided that $\Mh/\MBH\ll\MBH/a\ll1$ and the tide is slow compared with the precession. In contrast to the magnetic case, $c_\beta$ vanishes in the circular limit $\beta\to-\infty$, because the slow part of the tidal energy is proportional to $e^2$ and not to $e$. Only this enhanced term vanishes in that limit. The other harmonics need not. The most negative value is $c_\beta\simeq-0.047$, near $\beta=-3.5$.

Table~\ref{tab:electric} compares Eq.~(\ref{eq:electricslope}) with the full sum over harmonics in Eq.~(\ref{eq:electric}). For the sum, we use the exact orbits of the potential $-\MBH/r-3\MBH^2/r^2$, which has the leading relativistic precession. In this potential $\Omega_\psi/\Omega_r=L/(L^2-6\MBH^2)^{1/2}$, and bound orbits that do not fall into the center need $L^2>6\MBH^2$. Between this limit and $4\MBH$ there are orbits with $2\Omega_\psi+n\Omega_r=0$ for $n\le-3$, the first at $L^2=54\MBH^2/5$. We approximate the capture threshold of the black hole by its weak-binding value, $L_{\rm cap}=4\MBH$, at both values of $a$. We remove the captured orbits by multiplying $f_0$ by the smooth cut of Sec.~\ref{sec:light}, here with $x=(L/4\MBH-1)/0.1$, and we include the derivative of the cut in $\partial_Lf_0$. No denominator $2\Omega_\psi+n\Omega_r$ vanishes for the orbits that remain.

The energy profile is $(1-s^2)^3$ with $a'=a(1+0.01s)$ for the semi-major axes $a'$ in the band. The integrals use 6 Gauss--Legendre nodes in $s$ and 80 in each of the two ranges of $L$, 512 points in eccentric anomaly and harmonics $|n|\le25$. The tabulated digits remain unchanged when we double the number of quadrature nodes, quadruple the number of points in eccentric anomaly or extend the harmonic sum to $|n|=100$. A band of width 0.3\% instead of 1\% changes the values by about 0.03\% at most. The terms other than the leading one add about $1$ to $6$ in units of $\Mh/\MBH$. Without capture, the isotropic value to leading Keplerian order is $\tfrac{13}{10}\left(\tfrac{33}{8}-\tfrac{13}{16}\right)=4.31$.

\begin{table}[t]
\caption{Slow electric Love number $k^{E}_{\rm slow}$ of a light halo, in units of $\Mh/\MBH$ with $L_0=a$, for orbits in a narrow band of energy, with the orbits below $L=4\MBH$ removed by a smooth cut. Columns marked ``full'' use Eq.~(\ref{eq:electric}), and $c_\beta a/\MBH$ is the leading term without the cut, Eq.~(\ref{eq:electricslope}). The label $\beta$ describes the distribution before the cut. The cut makes $f_0$ depend on $L$ even for $\beta=0$, and the full columns include its derivative.}
\label{tab:electric}
\begin{ruledtabular}
\begin{tabular}{lrrrr}
 & \multicolumn{2}{c}{$a=10^3\,\MBH$} & \multicolumn{2}{c}{$a=10^4\,\MBH$}\\
$\beta$ & full & $c_\beta a/\MBH$ & full & $c_\beta a/\MBH$\\
\colrule
$+0.25$ & 17.6 & 12.8 & 133.8 & 128.2\\
$0$ & 4.1 & 0 & 4.3 & 0\\
$-0.25$ & $-7.2$ & $-10.8$ & $-104.6$ & $-108.2$\\
$-0.5$ & $-16.4$ & $-19.5$ & $-192.3$ & $-195.3$\\
$-1$ & $-29.5$ & $-31.7$ & $-315.3$ & $-317.5$\\
$-2$ & $-42.1$ & $-43.3$ & $-431.9$ & $-432.9$\\
\end{tabular}
\end{ruledtabular}
\end{table}

\subsection{Range of validity}
Relativistic precession dominates only if $\Mh/\MBH$ is well below about $\MBH/a$. The same condition keeps the self-gravity of the response small. This is a scaling argument, and it does not apply near a collective mode of the halo. Equation~(\ref{eq:electricslope}) then implies that $|k^{E}|$, defined with $L_0=a$, remains small compared with 1, however large the ratio $a/\MBH$.

The tide must also be slower than the precession and too weak to drive large changes in eccentricity (Kozai--Lidov cycles). For a light companion of mass $m$ on a circular orbit of radius $d$, the part of the tide at twice the orbital frequency $(\MBH/d^3)^{1/2}$ can be compared with the slow harmonic, which for nearly circular orbits has twice the precession rate $\nu_{\rm c}=3\MBH^{3/2}/a^{5/2}$. The two are equal, $2(\MBH/d^3)^{1/2}=2\nu_{\rm c}$, at $d=(a/3\MBH)^{2/3}a$, as in the magnetic case, or $48a$ for $a=10^3\,\MBH$. This separation marks a crossover. The slow limit needs $d$ to be several times larger, since the ratio of the two frequencies falls only as $d^{-3/2}$. At the crossover, the rate at which the tide changes the orbits is smaller than the precession rate by a factor of order $(m/\MBH)(3\MBH/a)$, so the forcing is weak. A weak tide can still be resonant with some orbits, and the response then has to be calculated at finite frequency.

When the halo outweighs the hole, self-gravity enters the electric response at leading order, and Eq.~(\ref{eq:electric}) is not sufficient. The response is then also sensitive to the radial-orbit instability, which is an $\ell=2$ mode. We leave that regime, and the polar problem in full general relativity, to future work.

\section{Tests}
\label{sec:tests}

\begin{table*}[t]
\caption{Particle integrations compared with the predicted response. Values in the first three groups are $[k-\kst]/[\kst-\kirr]$, so that the strictly static closure gives $0$ and the irrotational closure $-1$. The last two groups test the orbital response alone, in arbitrary units. OM is the Osipkov--Merritt model with $\beta(R)=0.5$.}
\label{tab:tests}
\begin{ruledtabular}
\begin{tabular}{llcc}
Halo & Tide & Particles & Theory\\
\colrule
$R=a_0$, $\beta=-1.5$ & slow & 1.1535 & 1.1536\\
$R=a_0$, $\beta=0$ & slow & 0.0006 & 0\\
$R=a_0$, $\beta=0.25$ & slow & $-0.232$ & $-0.232$\\
\colrule
$R=a_0$, $\beta=0.25$ & $\omega=0.3\,\Omega(R)$ & $-0.2081$ & $-0.2083$\\
$R=a_0$, $\beta=0$ & $\omega=0.4\,\Omega(R)$ & 0.0666 & 0.0661\\
$R=a_0$, $\beta=-0.5$ & $\omega=0.3\,\Omega(R)$ & 0.4866 & 0.4879\\
\colrule
$R=a_0$, OM & slow & $-0.2345$ & $-0.2336$\\
$R=a_0$, OM & $\omega=0.3\,\Omega(R)$ & $-0.2168$ & $-0.2159$\\
$R=a_0$, early rise & $\omega=0.3\,\Omega(R)$ & $-0.0905$ & $-0.0906$\\
\colrule
Eccentric Schwarzschild orbits & slow & $4.789\times10^6$ & $4.791\times10^6$\\
\colrule
Precession cancels for some orbits & switched on in 60 orbits & $-113.852$ & $-113.851$\\
 & switched on in 180 orbits & 52.2558 & 52.2553\\
\end{tabular}
\end{ruledtabular}
\end{table*}

\emph{Particle integrations.} These integrations test the orbital response to a given field, but not the field equations. We followed between about 2000 and 18\,000 particles through a slowly switched-on axial field, subtracting runs with opposite field sign so that only odd orders in the amplitude remain, and compared the average response with the prediction (Table~\ref{tab:tests}). The Schwarzschild test uses exact geodesics with semi-major axes from $25$ to $35\,\MBH$ and $L$ from $4.6$ to $5.2\,\MBH$. The last test uses a $1/r^2$ potential to mimic relativistic precession, in a halo where the precession cancels for some orbits. In this test, the finite switch-on time can change the sign of the response, and we therefore include it in the prediction. The switch-on is $u^3(10-15u+6u^2)$ over 60\% of the run, and the response is averaged over the rest. In these two runs, the integrations agree with the prediction to 1 part in $10^5$. Doubling the time step changes the result by 4 parts in $10^5$, which we take as the numerical precision of the two runs. Changing the field amplitude by a factor of 4 leaves the result unchanged to seven digits. For switch-on times of about 1000 orbits or more, the predicted response is within 0.02\% of its finite limiting value. We did not simulate this limit. The other entries of Table~\ref{tab:tests} agree less closely. The finite-frequency and OM cases agree to between 0.0001 and 0.0013 in the units of the table and the Schwarzschild case to 4 parts in $10^4$, while the isotropic case, where the prediction is zero, has an absolute residual of 0.0006. Among the resonances, at $\omega=5\,\Omega(R)$ and $\beta=0.25$, the particle integrations gave $-1.15$. The predicted values range from $-1.18$ to $-1.24$, depending on the smoothing of the resonances.

\emph{Electric-type tide.} We followed particles in the potential $-\MBH/r-3\MBH^2/r^2$ through a slowly switched-on quadrupole field. Times here are in units of $(a^3/\MBH)^{1/2}$. In each run the switch-on is $u^3(10-15u+6u^2)$ over the first 80\% of the time, and the measured moment, $\int r^2Y_{20}\,\delta f$, is averaged over the remaining 20\% with a normalized $\sin^2$ weight. Particles are placed on Gauss--Legendre nodes in semi-major axis, which labels the energy, and in $L$, at 15 orientations, with equally spaced orbital phases from a random starting value. To test the orbital evolution, we compare the measured moment with the prediction for the same switch-on history and quadrature nodes. We then recompute the prediction on a finer grid to assess the accuracy of the integral over the distribution.

In the first test, $a=50\,\MBH$ and the run lasts 150 time units. The distribution is $(1-x^2)^3(1-y^2)^3(1+0.6y)$, where $x$ and $y$ run from $-1$ to $1$ as the semi-major axis goes from $0.85a$ to $1.15a$ and $L$ from $0.6$ to $0.9\,(\MBH a)^{1/2}$, with 10 nodes in each variable. For steps of $0.0075$, $0.00375$ and $0.001875$ with 12\,000 particles (8 phases) the response is $-139.375$, $-139.460$ and $-139.465$ in arbitrary units, which converges at fourth order to $-139.466$. The prediction on the same nodes is $-139.461$, so they agree to 4 parts in $10^5$, and the closer agreement at the middle step is accidental. With 30\,000 particles (20 phases) the results at the two larger steps change by no more than $0.001$. With 24 nodes in $L$ the prediction is $-139.456$, a change of $0.005$. This is comparable to the difference between the extrapolated particle result and the prediction on the original nodes. In the slow limit it is $-140.093$.

We performed two further tests. Removing the $1/r^2$ term makes the orbits exactly Keplerian. The $(2,-2)$ and $(-2,2)$ harmonics then have zero frequency. Their paired contribution to the measured quadrupole vanishes, even though the distribution depends on $L$. This run tests the treatment of the degenerate harmonics, but it does not measure the two isotropic ratios of Sec.~\ref{sec:electric}. The response is $-84.967$ at the step $0.00375$ and $-85.138$ at twice that step, against a prediction of $-84.956$. The last test has $\beta=-0.5$ and $a=10^3\,\MBH$, with the capture cut of Table~\ref{tab:electric} and the energy profile $(1-s^2)^3$ of that table with the wider band $a'=a(1+0.05s)$. We used a time-transformed symplectic integrator, 4 nodes in $s$, 16 nodes in $L$ across the cut, and 4 phases. Above the cut, the result needs a fine grid in $L$, because the precession phase varies rapidly at small $L$. With 48 nodes there and a run of 300 time units, the response is $-20.10$ in the units of the table, against a prediction of $-20.09$ on the same nodes. The longer run used 128 nodes in $L$ above the cut and lasted 2000 time units. The measured and predicted responses both equal $-16.475$. On the same grid, the predicted slow-limit response is $-16.55$. With 6 or more nodes in $s$ the three predictions become $-20.08$, $-16.458$ and $-16.54$. The coarse grid in $s$ therefore shifts the values by about 0.1\%, less than the 0.5\% effect of the finite switch-on in the longer run. The slow value lies within 1\% of the entry for the narrower band. These runs test the orbital sums in Eq.~(\ref{eq:electric}), but not the full relativistic corrections.

\emph{Circular orbits at finite frequency.} Relativistic geodesics in the perturbed metric agree with the circular-orbit response to about 1 part in 5000 or better in five time-dependent cases away from resonance, and to 0.1\% in the static case. A case within 1\% of the resonance $\omega=\Omega+\kappa$ still differed by 6\% after 400 orbits, although the discrepancy decreased as the switch-on time increased.

\emph{Field equations.} For $\ell=2$, $3$ and $4$ and five frequencies on a relativistic background, separately computed $U$, $X$ and $\tau$ satisfy the conservation law to about 50 digits in extended-precision arithmetic, which checks the algebra. Equation~(\ref{eq:medium}) was verified symbolically for $\mu=1$ and to 15 digits for Eq.~(\ref{eq:mu}). Our code reproduces the $K=0$ Love numbers of Ref.~\cite{ZhaoPani2026} and returns zero for an isolated black hole to about 1 part in $10^{13}$. At large radius the relativistic circular-orbit result agrees with the weak-field one to 4 parts in $10^5$.

\section{Discussion}
\label{sec:discussion}

The collisionless response contains the two familiar fluid closures as limits. An isotropic halo in a slow axial tide of even $\ell$ obeys the strictly static closure if its orbits precess and none are lost to the hole, and at high frequency the velocity field becomes irrotational. The slow response of an anisotropic halo is described by neither closure, and its sign and size are controlled by apsidal precession. The magnetic Love number depends on the amount of matter around the black hole and on how that matter orbits. In principle, it could probe both.

The electric quadrupole provides a different test of the collisionless response. Its orbit-averaged component makes the slow and strictly static responses differ even for isotropic orbits. For a light halo without capture, the ratio is $53/66$ to leading Keplerian order when the tide varies slowly compared with the apsidal precession. For anisotropic orbits the harmonic at twice the precession frequency can dominate the electric response. Our calculation neglects the self-gravity of the perturbed halo and does not determine the full relativistic polar response.

Our results have several limitations. The mixed-orbit results are first order in the halo mass, or leading order in compactness. For spikes near $r_t$ we keep the precession that the spike causes but not the feedback of the response. The static circular-orbit equation is exact within the linearized theory. At finite frequency we compute the near-zone response of the orbits, not the full relativistic scattering problem, and we have computed neither quasinormal frequencies with the kinetic stress-energy nor the phase shift in a gravitational-wave signal.

All our halos end at a finite radius. The outer edge dominates the response of circular-orbit halos and of spikes. For a spike with $R=1000\,\MBH$, the ratio $\ksl/\kst$ is $-4.4$ for the energy cut and $-97$ for the spatial cut. The shape of the edge of a spike is an assumption, which matters most between about $2$ and $4\,r_t$. We also take the spikes to be undisturbed, spherical and adiabatically grown around a nonrotating black hole, and the anisotropy profiles of the halos are not fitted to a simulation. We model capture with a stationary loss cone and neglect the flux through a tidally perturbed loss cone. Capture is important at $a\lesssim100\,\MBH$.

We have not studied global stability. For cold circular halos we find only a local indication of instability, and radially biased models may be unstable as well. In particular, polytropic models with $f_0\propto L^{-2\beta}$ are subject to the radial-orbit instability for any $\beta>0$ \cite{PalmerPapaloizou1987}, although the growth rates become exponentially small as $\beta\to0$ \cite{Polyachenko2011}. The models with constant $\beta>0$ in Table~\ref{tab:beta} have the same dependence on $L$ and may share this instability, in which case their slow-tide values are formal.

One extension would treat a companion orbiting inside the spike. Others would address the exact kinetic wave equation for ringdown and the polar response with self-gravity in full general relativity. Orbit-averaged linear theory for anisotropic clusters around a massive object \cite{Tremaine2005} would be a natural starting point for the collective part of that problem.

\section*{Conflicts of interest}
The authors have no conflicts of interest to declare.

\section*{Acknowledgment}
This research received no specific grant from any funding agency in the public, commercial or not-for-profit sectors. We used Anthropic Claude (Opus 5.5 ) to check the consistency of numerical estimates and for language editing, limited to improving grammar, clarity, and readability. We manually verified all AI-generated suggestions and implemented changes only when considered necessary.

\appendix

\section{Stress-energy and its projection}
\label{app:stress}
For canonical momenta, the stress-energy tensor is
\begin{equation}
T_t{}^{\mu}=-\frac{1}{\sqrt{-g}}\int\dd^3p\;f\,H\,\frac{\partial H}{\partial p_\mu},\qquad \mu\neq t .
\end{equation}
The definition of $U$ is equivalent to $r^2\,\delta T_t{}^A=-U\,S^A$. We insert $f=f_0+f_1$ and $H=H_0+H_1$ and write $p^A$ for $p_A$ raised with the unit-sphere metric. In a static field, with $\sqrt{-g}=\sqrt{A/B}\,r^2\sin\theta$,
\begin{equation}
\begin{split}
U S^A={}&\frac{1}{r^2\sin\theta}\sqrt{\frac{B}{A}}\int\dd^3p\,\biggl\{A\,p^A f_1\\
&-f_0h_0\left[E\,S^A+\frac{A\,(S^Bp_B)\,p^A}{r^2E}\right]\biggr\} .
\end{split}
\label{eq:Umoment}
\end{equation}
Contracting with $S_A\,h_0/A$ and integrating over space gives, for $\ell=2$ and real $h_0$ (for other $\ell$ the factor 6 is $\ell(\ell+1)$),
\begin{equation}
\begin{split}
&6\int\!\sqrt{\frac AB}\,\frac{h_0}{A}\,U\,\dd r=-\int\dd\Gamma\,f_1H_1\\
&\quad-\int\dd\Gamma\,f_0\,\frac{h_0^2}{Ar^2}\left[E\,S_AS^A+\frac{A\,(S^Ap_A)^2}{r^2E}\right].
\end{split}
\label{eq:project}
\end{equation}
Both sides are symmetric bilinear forms in $h_0$, so varying them with respect to $h_0$ gives $U$ itself.

The Love number follows from Green's identity. Equation~(\ref{eq:h0}) is
\begin{equation}
\bigl(Py'\bigr)'-\frac{6A^{3/2}}{r^2B^{1/2}}\,y=16\pi\sqrt{\frac AB}\,U,\qquad P=A^{3/2}B^{1/2}.
\end{equation}
Let $y$ be the solution for $U=0$, with $y\to r^3$ outside. Outside, $P(r^3Q'-3r^2Q)=-5$. To first order in $U$,
\begin{equation}
(\ksl-\kst)L_0^5=\frac{16\pi}{15}\int\sqrt{\frac AB}\,y\,U\,\dd r .
\label{eq:green}
\end{equation}

\section{Circular orbits}
\label{app:circular}
Write $f_1=\{\chi,f_0\}$ with $\dd\chi/\dd t=H_1$ along the unperturbed orbit, and expand in the in-plane phase $\psi$ as $e^{im\psi}$. Let $q=h_0/r^2$. Near the circular orbit of angular momentum $L$ let $a_p=\partial^2H_0/\partial p_r^2$, $b_r=\partial^2H_0/\partial r^2$ and $\Omega_{,r}=\partial^2H_0/\partial L\,\partial r$, so that $\kappa^2=a_pb_r$. With $h_1=0$ and $s=m\Omega$, let $\chi=\chi_0+C_1\,\delta r+C_2\,p_r$. For unit angular amplitude,
\begin{equation}
\begin{split}
\chi_0&=\frac{iLq}{s},\qquad
C_1=-\frac{is}{a_p}\,C_2,\\
C_2&\left(\frac{s^2}{a_p}-b_r\right)=-Lq'-im\Omega_{,r}\chi_0 .
\end{split}
\end{equation}
In Eq.~(\ref{eq:project}) we integrate by parts to move the derivatives from $f_0$ to the other factors. After averaging over orbital planes the measure is $L\,\dd L\,\dd\psi\,\dd r\,\dd p_r$, and for $H_1\to-qL\,e^{im\psi}$
\begin{equation}
\begin{split}
-\int\dd\Gamma\,f_1H_1^*&=\int\dd\Gamma\,f_0\,\mathcal Q_m,\\
\mathcal Q_m&=-\{H_1^*,\chi\}-\frac1L\,\frac{\partial H_1^*}{\partial\psi}\,\chi .
\end{split}
\end{equation}
The second term comes from the factor $L$ in the measure. We evaluate $\mathcal Q_m$ on the circular orbit $r_c(L)$, where $\dd r_c/\dd L=-\Omega_{,r}/b_r$. With $\chi_0$ and $C_1$ inserted,
\begin{equation}
\mathcal Q_m=qL\frac{\dd}{\dd L}\!\left(\frac{qL}{\Omega}\right)+\frac{2q^2L}{\Omega}+LC_2\left(q'-\frac{m^2\Omega\,\Omega_{,r}}{\kappa^2}\,q\right),
\end{equation}
where $\dd/\dd L$ follows the sequence of circular orbits and $C_2=a_pL\,(q'-\Omega_{,r}q/\Omega)/(\kappa^2-m^2\Omega^2)$. Expanding the derivative and collecting terms, we obtain
\begin{equation}
\mathcal Q_m=\frac{3L}{\Omega}q^2-\frac{L^2\Omega_{,L}}{\Omega^2}q^2+\frac{a_pL^2}{\kappa^2-m^2\Omega^2}\left(q'-\frac{\Omega_{,r}}{\Omega}q\right)^2 .
\end{equation}
Now $\Omega=AL/(r^2E)$ and $a_p=AB/E$. On a circular orbit $\partial E/\partial r=0$ at fixed $L$, so $L(q'-\Omega_{,r}q/\Omega)=E\,\Omega\,(h_0/A)'$, while $L^2\Omega_{,L}/\Omega^2=L/\Omega-L^2/E$. Hence, with $E$ the particle energy,
\begin{equation}
\mathcal Q_m=\frac{2E h_0^2}{Ar^2}+\frac{L^2h_0^2}{r^4E}+\frac{AB\,E\,\Omega^2}{\kappa^2-m^2\Omega^2}\left[\left(\frac{h_0}{A}\right)'\right]^2 .
\end{equation}
The sum over $m$ carries the weights $\ell(\ell+1)\hat w_m/4\pi$, with
\begin{equation}
\begin{split}
\hat w_m&=\frac{4\pi}{\ell(\ell+1)}\,\frac{|\partial_\theta Y_{\ell m}(\pi/2,0)|^2}{2\ell+1},\qquad \sum_m\hat w_m=\tfrac12,\\
c_\ell&=\sum_m\hat w_m\frac{\Omega^2}{\kappa^2-m^2\Omega^2}.
\end{split}
\end{equation}
The first two terms cancel the second integral in Eq.~(\ref{eq:project}), which by itself is the irrotational contribution $-(\rho+p_t)h_0$. Since $\int f_0E\,\dd^3x\,\dd^3p=\int4\pi r^2\rho\sqrt{A/B}\,\dd r$, the last term leaves
\begin{equation}
\int\!\sqrt{\frac AB}\,\frac{h_0}{A}\,U\,\dd r=\int\rho\,r^2A^{3/2}B^{1/2}c_\ell\left[\left(\frac{h_0}{A}\right)'\right]^2\dd r .
\end{equation}
Both sides are quadratic in $h_0$. Varying $h_0$ and integrating by parts gives Eq.~(\ref{eq:Ucirc}). Only $m$ with $\ell+m$ odd contribute, and for $\ell=2$, $\hat w_{\pm1}=1/4$. At finite frequency, with $s=m\Omega-\omega$, the same procedure gives
\begin{equation}
X=-2\sum_m\hat w_m\,\frac{\kappa^2h_1+ir^2\left(s\,q'-m\Omega_{,r}\,q\right)}{\kappa^2-s^2},
\label{eq:Xcirc}
\end{equation}
while $U$ follows from the variation of
\begin{equation}
\begin{split}
\mathcal L_m={}&\left(\frac{3mL}{s}-\frac{m^2L^2\Omega_{,L}}{s^2}\right)|q|^2+\frac{AB}{E}L^2\left|\frac{h_1}{r^2}\right|^2\\
&+\frac{AB}{E}\,\frac{L^2\left|q'-m\Omega_{,r}q/s-ish_1/r^2\right|^2}{\kappa^2-s^2}
\end{split}
\end{equation}
with respect to $h_0$. The shear stress $\tau$ is the part proportional to $S_{(A:B)}$ of the moment
\begin{equation}
\delta T_{AB}=\frac{1}{\sqrt{-g}}\int\dd^3p\;f_1\,\frac{A\,p_Ap_B}{E},
\end{equation}
which we evaluate with the same $\chi$ and the same integration by parts. Since we derive $U$, $X$ or $\tau$ without using the conservation law, we can use it to check all three quantities independently (Sec.~\ref{sec:tests}).

\section{General distributions}
\label{app:general}
We evaluate Eq.~(\ref{eq:project}) for $\ell=2$ and combine it with Eq.~(\ref{eq:green}). For randomly oriented orbital planes $\avg{S_AS^A}=6/4\pi$ and $\avg{(S^Ap_A)^2}=3L^2/4\pi$, and the in-plane harmonics $m=\pm1$ contribute equally. With $\hat q=h_0/r^2=Ay/r^2$ and $f_1$ from Eq.~(\ref{eq:f1}) at $\omega=0$, we obtain
\begin{equation}
\begin{split}
(\ksl-{}&\kst)L_0^5=-\frac{2}{15}\int\dd\Gamma\,\biggl\{L^2\avg{\hat q^{\,2}}_t\,\partial_Ef_0\\
&+L\,\partial_Lf_0\,(LS)+f_0\,\frac{r^2\hat q^{\,2}}{A}\left[2E+\frac{AL^2}{r^2E}\right]\biggr\},
\end{split}
\label{eq:three}
\end{equation}
where $S=\sum_n|z_n|^2/\omega_n$ and we have used Parseval's theorem. The factor $2/15$ is $(16\pi/90)(3/4\pi)$. In the first term we change variables at fixed $r$ and $p_r$, where $(\partial E/\partial L)_{r,p_r}=AL/(r^2E)$ and
\begin{equation}
\left.\frac{\partial f_0}{\partial L}\right|_{r,p_r}=\frac{AL}{r^2E}\,\partial_Ef_0+\partial_Lf_0 .
\end{equation}
Integrating by parts over $L$, with $\dd\Gamma\propto L\,\dd L$, gives
\begin{equation}
\begin{split}
-\int\dd\Gamma\,L^2\hat q^{\,2}\,\partial_Ef_0={}&\int\dd\Gamma\,f_0\,\frac{r^2\hat q^{\,2}}{A}\,\frac1L\left.\frac{\partial(L^2E)}{\partial L}\right|_{r,p_r}\\
&+\int\dd\Gamma\,L\,\partial_Lf_0\,\frac{E\,r^2\hat q^{\,2}}{A}.
\end{split}
\end{equation}
There is no boundary term if $f_0$ goes to zero at the edges of the occupied region. A sharp edge is the limit of a steep one, and its contribution is contained in $\partial_Lf_0$. Since $\partial(L^2E)/\partial L=L\,[2E+AL^2/(r^2E)]$, the first integral cancels the last term of Eq.~(\ref{eq:three}) exactly, which proves $\ksl=\kst$ for $\partial_Lf_0=0$. The remaining terms give Eq.~(\ref{eq:general}), because $r^2\hat q^{\,2}/A=Ay^2/r^2$. In the weak field the last term of Eq.~(\ref{eq:three}) equals $-\frac{4}{15}\Mh\avg{r^4}=(\kirr-\kst)L_0^5$, and keeping $\omega$ in Eq.~(\ref{eq:f1}) gives Eq.~(\ref{eq:kw}).

As a check, we compared the bracket in Eq.~(\ref{eq:general}) for near-circular orbits in Schwarzschild with the first-order effect of $\mu-1$ in Eq.~(\ref{eq:medium}), which it reproduces. Numerically, the two agree to 3\% for a distribution of relative width $0.003$ in $L$, and the discrepancy decreases in proportion to the width.

\section{High-frequency gravitational waves}
\label{app:waves}
We derive Eq.~(\ref{eq:V}) for $p_r=0$. In a background that satisfies the Einstein equations, the $r$-$A$ and $A$-$B$ equations for fields $\propto e^{-i\omega t}$ are
\begin{equation}
\begin{split}
i\omega r^2\left(\frac{h_0}{r^2}\right)'={}&\left[\omega^2-\frac{(\ell-1)(\ell+2)A}{r^2}\right]h_1\\
&-16\pi A\,p_t\,(h_1+X),
\end{split}
\label{eq:rA}
\end{equation}
\begin{equation}
\frac{i\omega h_0}{A}+\sqrt{\frac BA}\left(\sqrt{AB}\,h_1\right)'=8\pi\tau .
\label{eq:AB}
\end{equation}
The conservation law follows from them. With $\delta U=U+(\rho+p_t)h_0$ it reads
\begin{equation}
\begin{split}
-\frac{i\omega}{A}\,\delta U&-\frac{1}{r^2}\sqrt{\frac BA}\left[r^2\sqrt{AB}\,p_t\,(h_1+X)\right]'\\
&-\frac{(\ell-1)(\ell+2)}{2r^2}\,\tau=0 .
\end{split}
\label{eq:cons}
\end{equation}

Let $\lambda=(\ell-1)(\ell+2)$. We assume $\omega\gg\Omega,\kappa$ and a background that varies smoothly on the scale $1/\omega$. We retain the kinetic terms to leading order in compactness, where $A=B=1$, $\Omega_{,L}=\Omega/L$ and $\Omega_{,r}=-2\Omega/r$. Corrections are smaller by $(\Omega r)^2$. Two sums over $m$ are needed. The addition theorem expresses them through derivatives of the Legendre polynomial at unit argument,
\begin{equation}
\sum_m\hat w_m=\frac{P_\ell'(1)}{\ell(\ell+1)}=\frac12,\qquad
\sum_m m^2\hat w_m=\frac{P_\ell''(1)}{\ell(\ell+1)}=\frac{\lambda}{8}.
\end{equation}

For a wave, $\partial_r\sim\omega$. Equation~(\ref{eq:rA}) gives $r^2q'=-i\omega h_1[1-\lambda/(r^2\omega^2)]$. In Eq.~(\ref{eq:Xcirc}) $s=m\Omega-\omega$, terms odd in $m$ cancel in the sum, and
\begin{equation}
X=-h_1\left(1-\frac{\lambda}{r^2\omega^2}\right).
\end{equation}
Hence $X\to-h_1$, and the last term of Eq.~(\ref{eq:rA}) does not contribute at order $\omega^0$.

To find $\tau$ we need $\delta U$ at order $\omega^{-2}$, where $\mathcal L_m$ gives two contributions. Its first bracket, averaged over $\pm m$, is $-4m^2L\Omega q^2/\omega^2$. In the static case it is $2r^2q^2$ and stands for $\rho h_0^2$. With $L\Omega=2p_t/\rho$ and the second sum above, it contributes $-\lambda p_th_0/(r^2\omega^2)$ to $\delta U$. In the last term of $\mathcal L_m$ the leading parts of $q'$ and $ish_1/r^2$ cancel and leave $i\lambda h_1/(\omega r^4)$. Varying with respect to $h_0$ and using $h_1'=-i\omega h_0$ from Eq.~(\ref{eq:AB}), we find $+\lambda p_th_0/(r^2\omega^2)$, which cancels the first contribution. The shear stress then follows from the radial term of Eq.~(\ref{eq:cons}),
\begin{equation}
\frac{\lambda}{2r^2}\,\tau=-p_t\,(h_1+X)'=\frac{i\lambda\,p_t\,h_0}{r^2\omega},
\end{equation}
which is Eq.~(\ref{eq:tau}) for every $\ell\ge2$. We confirmed this by a series expansion of the full expressions for $\ell=2$ and $3$ in a flat background.

Equation~(\ref{eq:AB}) now gives, to the order needed,
\begin{equation}
h_0=\frac{i\sqrt{AB}}{\omega}\left(\sqrt{AB}\,h_1\right)'\left[1+\frac{16\pi Ap_t}{\omega^2}\right].
\end{equation}
We insert this in Eq.~(\ref{eq:rA}). In the correction term two radial derivatives give $-\omega^2$, so it contributes at order $\omega^0$:
\begin{equation}
r^2\,\frac{\dd}{\dd r}\!\left[\frac{1}{r^2}\frac{\dd(\sqrt{AB}\,h_1)}{\dd r_*}\right]+\left[\omega^2-\frac{\lambda A}{r^2}-16\pi Ap_t\right]h_1=0 ,
\end{equation}
where $\dd r_*=\dd r/\sqrt{AB}$. With $h_1=r\psi/\sqrt{AB}$ this becomes $\dd^2\psi/\dd r_*^2+(\omega^2-V)\psi=0$, where
\begin{equation}
V=\frac{\lambda A}{r^2}+\frac{2AB}{r^2}-\frac{(AB)'}{2r}+16\pi Ap_t .
\end{equation}
For $p_r=0$, $(AB)'=A(4M/r^2-8\pi r\rho)$, and Eq.~(\ref{eq:V}) follows. Without $\tau$, the last term is absent, and $V$ is the irrotational potential.

\bibliography{references}

\end{document}